\ifdefined\pdfminorversion
\fi
\documentclass[11pt,a4paper]{article}
\usepackage[a4paper,margin=23mm]{geometry}
\usepackage{amsmath,amssymb}
\usepackage{microtype}
\usepackage[hidelinks]{hyperref}
\usepackage{tikz}
\newcommand{\ket}[1]{\lvert #1\rangle}
\newcommand{\bra}[1]{\langle #1\rvert}
\newcommand{\Tr}{\operatorname{Tr}}
\newcommand{\E}{\mathbb E}
\newcommand{\I}{\mathbb I}
\title{Stochastic Complex Spacetime and the Black Hole Information Loss Problem}
\author{Partha Ghose$^{1}$ and Aniruddha Chakraborty$^{2}$\\[4pt]
\small $^{1}$Tagore Centre for Natural Sciences and Philosophy, Kolkata, India\\
\small $^{2}$Indian Institute of Technology Mandi, Himachal Pradesh, India}
\date{}
\begin{document}
\maketitle

\begin{abstract}
Can an exterior observer recover the entire quantum state of the
matter that formed a black hole after the hole has evaporated?
We assume that the imaginary parts of the coordinates on a physically
real complex spacetime manifold represent intrinsic stochastic degrees
of freedom of the underlying physical systems. We apply the
Knill--Laflamme criterion to identify the correlations required for
recovery from the radiation and the detector's quantum memory.
We propose a dynamical law of correlated stochastic quantum exchange
between the black hole and the outgoing radiation. Synchronous
reversals leave the exchange strength unchanged within each history.
We define completion of an emission by the vanishing occupation of
the corresponding black hole excitation. We demonstrate that the
complete conversion of an information-bearing excitation of the
black hole into an outgoing radiation excitation preserves its
entire quantum state, including its entanglement with external
systems. Consequently, provided evaporation proceeds according to
this law, no quantum information is lost.
\end{abstract}

\section{Introduction}

The black hole information loss problem arises from the apparent conflict between unitary quantum evolution and the production of thermal radiation in the semiclassical description of black hole evaporation \cite{Hawking}. If a black hole formed from a pure quantum state evaporates completely into radiation whose state is independent of that initial state, information about the initial state is lost.

In our study of quantum measurement \cite{GhoseChakraborty} we
assumed that the complete system, including the apparatus, evolves
unitarily. We retain that assumption here. On a physically real
complex spacetime manifold the imaginary parts of the coordinates
represent intrinsic stochastic degrees of freedom of the underlying
physical systems. A coordinate chart assigns definite labels to
points. What fluctuates from one physical history to another is
the displacement described by those labels.

We regard a material system as a persistent pattern of correlations
among these stochastic degrees of freedom. This view applies equally
to the collapsing matter and to the apparatus that detects the
radiation. It suggests a specific question. When the black hole
disappears, can the correlations that encoded the initial quantum
state be recovered in the outgoing radiation and the detector?

In a measurement we seek a definite record of one observable.
Here we require much more. The exterior system must retain the
relative phases of an arbitrary superposition and any entanglement
with a distant system. We therefore begin with the requirement of
complete recovery and work backwards to determine what it demands
of the dynamics. We then propose a law of exchange
across the classical horizon. Its central prediction concerns two
independently defined quantities. One is the occupation of an
excitation in the black hole. The other is the fidelity with which
an exterior observer can recover its quantum state.

Osuga and Page~\cite{OsugaPage} described a continuous unitary
transfer between gravitational qubits and outgoing radiation.
Here we ask which fluctuations of the interaction preserve exact
transfer even when the observer has no record of their history.
The distinction between a stochastic displacement and the direction
of its motion will be important.

\section{The joint quantum state}

Let the complex spacetime coordinates be
\begin{equation}
 Z^\mu=X^\mu+iY^\mu,
 \label{complex}
\end{equation}
where $X^\mu$ and $Y^\mu$ are real. Along a physical history the
values of $Y^\mu$ describe the stochastic degrees of freedom in
a chart adapted to the real section. We assign no additional
random motion to the real coordinate labels. A schematic wave function for the combined system is
\begin{equation}
 \Psi(X_B+iY_B,X_R+iY_R,X_D+iY_D;\tau).
\end{equation}
The subscripts $B$, $R$ and $D$ refer to the black hole (including its initial matter), radiation and detector, respectively. The arguments collectively represent their configuration degrees of freedom; for radiation they include field degrees of freedom. The real parameter $\tau$ orders the evolution in the model.
It is distinct from the imaginary temporal component $Y^0$.
No identification with the proper time of a particular detector
is needed here. The detector may include a coherent quantum memory. A classical measurement record alone is not sufficient to recover
an arbitrary unknown quantum state, since it cannot preserve the
original quantum coherence and entanglement \cite{Horodecki2003}.

For simplicity, we consider a finite-dimensional Hilbert space
$\mathcal H_B$ of dimension $d$, representing the quantum
microstates of a black hole with a given initial mass.
These microstates are assumed to correspond to the same
semiclassical exterior geometry, to the accuracy of our model.
An arbitrary initial quantum state of the black hole can then
be written as
\begin{equation}
 \ket{\psi_B}=\sum_{n=1}^{d}c_n\ket{n}_B,
 \qquad \sum_n|c_n|^2=1.
\end{equation}
At the end of evaporation, all accessible quantum degrees of
freedom, including the outgoing radiation and any quantum memory
of the detector, are denoted collectively by $A$. All remaining
inaccessible degrees of freedom are denoted by $F$.

By inaccessible degrees of freedom we mean those that are
not available for observation or manipulation by an exterior
observer. During evaporation, these include degrees of freedom
associated with the black hole interior. After complete
evaporation, they may include unobserved environmental degrees
of freedom and any inaccessible physical degrees of freedom
represented by the imaginary components. Whether a degree of
freedom belongs to $A$ or $F$ depends on what the exterior observer
can access. A fluctuation may leave a record in $A$ even if its
microscopic history remains inaccessible. We assume neither a black
hole remnant nor a residual interior.

The question of information preservation is then whether the
initial quantum state of the black hole can be reconstructed
from the accessible degrees of freedom alone, without
requiring access to the inaccessible sector.

To test the full meaning of recovery, imagine that $B$ is initially
entangled with a distant quantum system $Q$ which never interacts
with the black hole, the radiation or the detector. We call $Q$ a
reference system. A successful recovery acting on $A$ alone must
restore the original joint state with $Q$. Unitary evolution of
the complete system allows correlations with $Q$ to pass into $F$,
so global unitarity alone cannot settle this question.

\section{The information-preservation criterion}

Preserving probabilities is not sufficient. For example, replacing
\[
 c_0\ket{0}+c_1\ket{1}
 \quad\hbox{by}\quad c_0\ket{0}+c_1 e^{i\theta}\ket{1}
\]
preserves the norm for every value of $\theta$. If $\theta$ is uniformly random and unobserved, averaging removes the off-diagonal elements of the density matrix. The two initially orthogonal states $(\ket{0}\pm\ket{1})/\sqrt{2}$ then become indistinguishable. The stochastic law must therefore preserve recoverable quantum coherence, not just total probability.

In addition to the quantum degrees of freedom of the initial
black hole, the complete system includes those of the radiation
field, the detector and any other environmental degrees of
freedom participating in the evolution. We refer collectively
to these as auxiliary degrees of freedom and assume that they
are initially in a fixed state $\ket{a_0}$, independent of the
initial quantum state of the black hole.

Let $Y$ denote a history of the physical fluctuations and $U_Y$
the unitary evolution conditional on that history. We assume a
fixed probability law $d\mu(Y)$ independent of the unknown input.
This is a modelling assumption for the stochastic Hamiltonians
considered here. The distribution of the detector readings can
still depend on the input through the interaction.

The final Hilbert space of the complete system is decomposed
as $\mathcal H_A\otimes\mathcal H_F$, where $\mathcal H_A$
and $\mathcal H_F$ describe the accessible and inaccessible
degrees of freedom, respectively. Expanding the final joint
state in an orthonormal basis of $\mathcal H_F$, we obtain
\begin{equation}
 U_Y(\ket n_B\otimes\ket{a_0})
 =\sum_a \ket{A_{an}(Y)}_A\otimes\ket{f_a}_F,
\end{equation}
where $\{\ket{f_a}_F\}$ is an orthonormal basis of
$\mathcal H_F$ and $\ket{A_{an}(Y)}_A$ is the corresponding
vector in $\mathcal H_A$. These accessible vectors need
not individually be normalized or mutually orthogonal.

This representation makes explicit the correlations between
the accessible and inaccessible degrees of freedom generated
during evaporation. It is particularly convenient because
we subsequently trace over the inaccessible degrees of
freedom to obtain the quantum state available to the
exterior observer.

Define linear operators $K_a(Y)$ from $B$ to $A$ by
\[
 K_a(Y)\ket n=\ket{A_{an}(Y)}.
\]
The observable final state for an input density matrix $\rho$ is
\begin{equation}
 \mathcal N(\rho)=\int d\mu(Y)\sum_a
 K_a(Y)\rho K_a(Y)^\dagger,
 \qquad
 \int d\mu(Y)\sum_a K_a(Y)^\dagger K_a(Y)=\I_B.
 \label{channel}
\end{equation}
This defines a linear, completely positive, trace-preserving map, a quantum channel. Any accessible record of the stochastic process is included in $A$.

Complete information preservation means that there exists a single physical recovery operation $\mathcal R$ acting on $A$ alone such that
\begin{equation}
 \mathcal R\bigl(\mathcal N(\rho)\bigr)=\rho
 \quad\hbox{for every }\rho.
 \label{recovery}
\end{equation}
The necessary and sufficient condition is
\begin{equation}
 \boxed{K_a(Y)^\dagger K_b(Y')=C_{ab}(Y,Y')\I_B,}
 \label{KL}
\end{equation}
where $C_{ab}(Y,Y')$ is independent of the initial state. This is the Knill--Laflamme criterion \cite{KL}, applied here to the complete evaporation channel. For continuous histories the condition is understood almost everywhere with respect to the product probability measure (or equivalently in a discrete Kraus representation of the channel in finite dimensions).

In terms of wave-function amplitudes, Eq.~\eqref{KL} reads
\begin{equation}
 \boxed{\langle A_{an}(Y)|A_{bm}(Y')\rangle
       = C_{ab}(Y,Y')\delta_{nm}.}
 \label{overlap}
\end{equation}
Thus the accessible vectors associated with different initial basis states must be orthogonal, even across different stochastic histories, while the overlaps for the same initial basis state must be independent of that state. Both requirements are needed to recover arbitrary superpositions.

For clarity, a short proof can be given using a discrete representation of Eq.~\eqref{channel}, in which the history probabilities are absorbed into operators $K_\alpha$. To represent collectively the inaccessible quantum degrees
of freedom in $F$ and the unobserved stochastic histories
of the underlying degrees of freedom, we introduce an auxiliary
Hilbert space $E$ with orthonormal basis $\ket{\alpha}_E$.
We then define an isometry
\begin{equation}
 W\ket\psi=\sum_\alpha K_\alpha\ket\psi\ket\alpha_E. \label{W}
\end{equation}
The reduced density matrix has elements
\begin{equation}
 (\rho_E)_{\alpha\beta}
       =\Tr(\rho K_\beta^\dagger K_\alpha).
\end{equation}
Equation~\eqref{KL} is precisely the condition that $\rho_E$ be independent of $\rho$.

The physical significance of Eqs.~(6)--(10) can be understood
through a simple example. Consider an initial black hole state
\[
 \ket{\psi_B}=c_0\ket{0}_B+c_1\ket{1}_B.
\]
Suppose that, after evaporation, the complete quantum state
takes the form
\[
 \ket{\Psi}_{AE}=
 \left(c_0\ket{0}_A+c_1\ket{1}_A\right)\otimes\ket{e}_E,
\]
where $\ket{e}_E$ is independent of the coefficients $c_0$
and $c_1$. The entire initial quantum state has been
transferred to the accessible subsystem $A$, including
the relative phase between its components. No information
about the initial state is retained in the inaccessible
subsystem $E$.

Consider, on the other hand, a final state of the form
\[
 \ket{\Psi}_{AE}=
 c_0\ket{0}_A\otimes\ket{e_0}_E+
 c_1\ket{1}_A\otimes\ket{e_1}_E,
\]
where $\ket{e_0}_E$ and $\ket{e_1}_E$ are orthonormal.
Tracing over the inaccessible subsystem gives
\[
 \rho_A=
 |c_0|^2\ket{0}_A\bra{0}_A+
 |c_1|^2\ket{1}_A\bra{1}_A.
\]
Although the probabilities associated with the two initial
basis states are preserved, their relative phase is no
longer recoverable from $A$ alone. Quantum information has
thus become inaccessible even though the evolution of the
complete system is unitary.

The physical content of Eqs.~\eqref{recovery} and \eqref{KL}
is that \emph{the final state of the inaccessible complement is
independent of the initial black hole state}.

Necessity follows because a recovery operation that restores every pure state must, in an isometric representation, map $W\ket\psi$ to $\ket\psi$ times an auxiliary state (equation (\ref{W})). Linearity applied to superpositions forces that auxiliary state to be the same for every $\ket\psi$. In particular, $E$ cannot retain information about the input.

To prove sufficiency, we diagonalize the positive
semidefinite matrix $C_{\alpha\beta}$ by a unitary
transformation of the operators $K_\alpha$.
The transformed operators $L_j$ then satisfy
\[
L_j^\dagger L_k=p_j\delta_{jk}\I_B,
\]
where $p_j\geq 0$ and $\sum_j p_j=1$.

For each $p_j>0$, set $V_j=L_j/\sqrt{p_j}$. The identity
$V_j^\dagger V_k=\delta_{jk}\I_B$ means that each $V_j$ encodes
the whole input state in a separate orthogonal subspace of $A$.
An observer can determine which subspace is occupied without
learning anything about the unknown coefficients $c_n$. Applying
$V_j^\dagger$ on that subspace restores the input. Explicitly, let
$P=\sum_j V_jV_j^\dagger$, with the sum over positive $p_j$, and
choose any fixed density matrix $\rho_0$ on $B$. Then
\[
 \mathcal R(\omega)=\sum_j V_j^\dagger\omega V_j+
 \Tr[(\I_A-P)\omega]\,\rho_0 .
\]
The last term makes this operation trace preserving on the entire
output space. It vanishes on
$\mathcal N(\rho)=\sum_k p_k V_k\rho V_k^\dagger$. Substitution
gives $\mathcal R(\mathcal N(\rho))=\sum_jp_j\rho=\rho$.
Since each $V_j$ acts only on the input, the same argument applies
with the identity operation on $Q$. This proves sufficiency.

For a pure input, $W$ in Eq.~\eqref{W} represents the possibly
mixed accessible state as part of a pure state on $AE$. This is
called a purification. For a mixed input one may first purify it
using $Q$. The auxiliary space $E$ accounts for both $F$ and the
averaging over unresolved histories. Its density matrix includes
off-diagonal terms between history labels. This is why checking
the probability distribution of the histories alone cannot establish
recoverability. Introducing $E$ makes no additional assumption about
the quantization of the stochastic variables.

\section{Complex Kruskal coordinates}

We next ask how to describe the physical fluctuations near the
horizon. We use a Schwarzschild geometry of fixed mass $M$ as a
local model. This allows us to examine regularity across the
horizon separately from the dynamics of evaporation.

Kruskal coordinates $(U,V)$ describe both sides of the Schwarzschild horizon without the coordinate singularity of Schwarzschild time \cite{Kruskal}. They are defined in the Appendix. With $G=c=1$, the metric and areal radius satisfy
\begin{align}
 ds^2&=-\frac{32M^3}{r}e^{-r/(2M)}\,dU\,dV+r^2d\Omega^2,\\
 UV&=\left(1-\frac{r}{2M}\right)e^{r/(2M)}.
 \label{radius}
\end{align}
Here $d\Omega^2$ is the metric on the unit two-sphere. The future horizon is $U=0$, $V>0$, and the right-hand exterior has $U<0$, $V>0$.

We introduce complex coordinates
\begin{equation}
 \mathcal U=U+i\xi,\qquad
 \mathcal V=V+i\eta,
 \label{Kruskalcomplex}
\end{equation}
where $\xi$ and $\eta$ represent the fluctuating degrees of freedom
in this chart. Their numerical values depend on the chart. A
physical prediction must be unchanged when the same fluctuations
and their law are expressed in different coordinates. Since the derivative of the right-hand side of Eq.~\eqref{radius} with respect to $r$ is $-e/(2M)$ at $r=2M$, the analytic inverse function theorem guarantees a regular complex radius $\widetilde r$ near the horizon, defined by
\[
 \mathcal U\mathcal V
 =\left(1-\frac{\widetilde r}{2M}\right)e^{\widetilde r/(2M)}.
\]
The corresponding complex metric is analytic there. 

A useful example of correlated displacements is
\begin{equation}
 \xi=-Us,\qquad \eta=Vs,
 \label{alignment}
\end{equation}
where $s$ is real and stochastic. The direction is suggested by the Schwarzschild time-translation symmetry, $U\mapsto e^{-\lambda}U$, $V\mapsto e^\lambda V$. Then
\begin{equation}
 \mathcal U\mathcal V=UV(1+s^2).
\end{equation}
The product $\mathcal U\mathcal V$ is real, and the real
branch of the radius remains real for sufficiently small
displacements. On the future event horizon, where $U=0$
and $V>0$, Eq.~\eqref{alignment} gives
\[
 \xi=0,\qquad \eta=Vs.
\]
Thus, while both imaginary components fluctuate away from
the horizon, only $\eta$ can fluctuate on the future horizon
itself. Consequently,
\[
 \mathcal U=0,\qquad \mathcal V=V(1+is),
\]
and the radial location of the horizon remains unchanged
at $\widetilde r=2M$.

The stochastic displacement is therefore along the
complexified horizon rather than across it. This is a
consequence of the particular correlation imposed between
the imaginary components in Eq.~\eqref{alignment}, not a general
restriction on the complexification of Kruskal coordinates.

\section{The quantum state of an emitted excitation}
\label{sec:exchange}

The displacements in Eq.~\eqref{alignment} are tangent to the
horizon at $U=0$. We postulate an interaction between physical
degrees of freedom on its two sides. It is the interaction that
transfers the state. No classical trajectory of the collapsing
matter has to cross the horizon outwards.

\subsection{Occupation and internal state}

For one elementary emission let $B$ denote the emitting register
and $A$ the corresponding accessible radiation mode. Each has
$d$ orthogonal occupied states $\ket n$, $1\le n\le d$, and an
additional state $\ket0$ orthogonal to them. From here on the label zero is reserved for the vacuum, whereas in Section~3 it labelled a logical basis state. The latter denotes
the absence of this particular excitation. The unknown state
$\ket\psi=\sum_{n=1}^d c_n\ket n$ belongs to the occupied subspace.
We work in the sector with one excitation, initially in $B$.
The two possibilities are
\[
 \ket{n,0}=\ket n_B\ket0_A,\qquad
 \ket{0,n}=\ket0_B\ket n_A .
\]
Define the transfer operator and occupation projectors by
\begin{equation}
 T=\sum_{n=1}^d\ket{0,n}\bra{n,0},\qquad
 N_B=T^\dagger T,\qquad N_A=TT^\dagger .
\end{equation}
Here $N_A+N_B=\I$. We call the emission complete when
$\langle N_B\rangle=0$. This definition makes no reference to
the coefficients $c_n$ or to the recovery of their relative phases.

\subsection{A coupling independent of the internal state}

We require the exchange to treat every internal state alike.
Under the same unitary change of basis in the two occupied spaces,
the matrix of transfer amplitudes must therefore commute with every
$U\in U(d)$. Commutation with diagonal phases makes this matrix
diagonal, and commutation with permutations makes its diagonal
entries equal. Thus the off-diagonal block transferring the
excitation is a scalar multiple of $T$.

We take the two sets of levels to be resonant, remove their common
free evolution and choose a fixed phase convention for a real
exchange amplitude. In this interaction picture the proposed
Hamiltonian for a history $Y$ is
\begin{equation}\label{H}
 H_Y(\tau)=\hbar g(\tau)s_B(\tau)s_A(\tau)S,\qquad
 S=T+T^\dagger .
\end{equation}
Here $g$ is real with dimensions of inverse time. The dimensionless
variables $s_B,s_A$ describe the orientations of the stochastic
motion specified in Section~\ref{sec:law}. The bilinear form makes
the interaction invariant under simultaneous reversal. The operator
$S$ is Hermitian, $S^2=\I$ in this sector, and the interaction
conserves the total excitation number. For matched level energies
$E_n$ it also commutes with the free Hamiltonian
$\sum_n E_n(\ket{n,0}\bra{n,0}+\ket{0,n}\bra{0,n})$.

\subsection{The completion condition}

Only the scalar coefficient of $S$ changes with $\tau$. Hamiltonians
at different times therefore commute for every history. Write
\begin{equation}
 \Theta_Y(t)=\int_0^t g(\tau)s_B(\tau)s_A(\tau)\,d\tau,\qquad
 U_Y(t)=\I\cos\Theta_Y(t)-iS\sin\Theta_Y(t).
\end{equation}
Here $t$ is an endpoint of the evolution parameter $\tau$. The
state at that point is
\begin{equation}\label{swap}
 \ket{\Psi_Y(t)}=\cos\Theta_Y(t)\ket{\psi,0}
               -i\sin\Theta_Y(t)\ket{0,\psi}.
\end{equation}
Thus the mean occupation of $B$ over unresolved histories is
$\E[\cos^2\Theta_Y(t)]$. Since the integrand is nonnegative,
the emission is complete precisely when
\begin{equation}\label{transfer}
 \boxed{\Theta_Y(t)\in\tfrac{\pi}{2}+\pi\mathbb Z
 \quad\text{almost surely}.}
\end{equation}
At completion the final state is $\pm i\ket{0,\psi}$.
The random phase multiplies all amplitudes equally.

\subsection{Exact recovery and entanglement}

A useful way of seeing the full force of this result is to stop
the interaction at an arbitrary stage. Let $V_{BA}$ send each occupied
basis vector in $B$ to its counterpart in $A$, and put
$p(t)=\E[\sin^2\Theta_Y(t)]$. Tracing out $B$ in
Eq.~\eqref{swap} removes the cross terms because its vacuum and
occupied states are orthogonal. For an input density operator $\rho$
the resulting channel is
\begin{equation}\label{erasure}
 \mathcal N_t(\rho)=p(t)V_{BA}\rho V_{BA}^\dagger+
                  [1-p(t)]\ket0_A\bra0_A .
\end{equation}
The vacuum is an observable indication that the excitation has
not arrived. For two orthogonal inputs the trace distance of
their outputs is $p(t)$, since the vacuum terms cancel. No
physical recovery operation can increase this distance. Thus,
for $d>1$ and access to $A$ alone, exact deterministic recovery
requires $p(t)=1$.

Conversely, take any joint input
$\ket{\Phi}_{BQ}=\sum_n\ket n_B\ket{q_n}_Q$, where the reference
vectors need not be orthogonal. Equation~\eqref{transfer} gives
\[
 \ket{\Phi}_{BQ}\ket0_A
 \longrightarrow
 \pm i\ket0_B\sum_n\ket n_A\ket{q_n}_Q .
\]
The entire joint state is restored by identifying the output basis
with the input basis. We have proved, within this exchange law,
\begin{equation}\label{equivalence}
 \boxed{\langle N_B\rangle=0
 \quad\Longleftrightarrow\quad
 \text{exact recovery from the outgoing mode}.}
\end{equation}
Here the occupation is averaged over histories. The statement
concerns a completed emission, without selecting a subset of
successful trials.

\section{Quantum tunnelling and the causal problem}

\subsection{Quantum tunnelling and complex coordinates}

Section~\ref{sec:exchange} specifies the interaction needed in our
model. Could the tunnelling description of Hawking emission supply
a physical basis for this interaction?

Classically, the event horizon constitutes a causal boundary:
no physical signal originating inside it can reach an
exterior observer. Quantum mechanics, however, permits
transitions between configurations that cannot be connected
by classical trajectories. A familiar example is quantum
tunnelling.

Indeed, Hawking radiation itself admits a semiclassical
description in terms of quantum tunnelling
\cite{ParikhWilczek}. Of particular interest to us is the
role played by the imaginary part of the action in this
description.

Consider the Schwarzschild metric expressed in ingoing
Eddington--Finkelstein coordinates,
\[
 ds^2=-f(r)dv^2+2\,dv\,dr+r^2d\Omega^2,
 \qquad f(r)=1-\frac{2M}{r},
\]
where $v$ is the advanced time coordinate. Like Kruskal
coordinates, these coordinates are regular at the future
event horizon.

In the semiclassical approximation, the wave function
of a radial massless mode can be written in the form
\[
 \psi\sim\exp\left(\frac{iI}{\hbar}\right),
\]
where $I$ is the classical action. For a mode of energy
$E$ measured at infinity, we write
\[
 I=-Ev+W(r).
\]
The massless Hamilton--Jacobi equation
\[
 g^{\mu\nu}\partial_\mu I\,\partial_\nu I=0
\]
then gives
\[
 -2E W'+f(r)(W')^2=0,
\]
where $W'=dW/dr$.

For the outgoing solution,
\[
 W'=\frac{2E}{f(r)}.
\]
Near the event horizon, $r=2M$, we have
\[
 f(r)\simeq 2\kappa(r-2M),
 \qquad \kappa=\frac{1}{4M},
\]
where $\kappa$ is the surface gravity of the black hole.
Consequently,
\[
 dW\simeq\frac{E}{\kappa}\frac{dr}{r-2M}.
\]
The important feature of this expression is the pole at
$r=2M$. The metric itself is regular there, but the
semiclassical outgoing action has a pole.

In the tunnelling calculation, the pole is bypassed by
continuing the radial coordinate into the complex plane.
The appropriate emission contour gives
\[
 \operatorname{Im}W=\frac{\pi E}{\kappa}.
\]
Since the probability factor associated with the
semiclassical wave function is proportional to
$\exp(-2\operatorname{Im}W/\hbar)$, we obtain
\begin{equation}
 \Gamma(E)\propto
 \exp\left(-\frac{2\pi E}{\hbar\kappa}\right).
 \label{thermal}
\end{equation}
This is the Boltzmann factor corresponding to the Hawking
temperature
\[
 T_H=\frac{\hbar\kappa}{2\pi},
\]
in units with $k_B=1$.

\subsection{Relevance to information preservation}

Equation~\eqref{thermal} fixes the relative emission weight for a
given energy. Equation~\eqref{erasure} describes the quantum state
carried by the emitted excitation. The first compares energies.
The second tests coherence between the internal alternatives at
a given energy. Recovering the thermal factor alone cannot decide
whether this coherence survives.

The imaginary radial contour in the tunnelling calculation and
the displacement of Eq.~\eqref{alignment} play different roles.
The latter keeps $\widetilde r$ real near the horizon. The
interaction of Eq.~\eqref{H} supplies the transfer between the
two registers.

\subsection{The causal structure of complex spacetime}

Consider two orthogonal occupied preparations $\ket a_B$ and
$\ket b_B$ in Section~\ref{sec:exchange}. The outgoing mode is
initially in its vacuum $\ket0_A$ in both cases.

For the first preparation, the probability of detecting
the state $\ket{b}_A$ is zero. For the second preparation,
Eq.~\eqref{swap} gives the probability
\[
 P_A(b|b)=\mathbb E[\sin^2\Theta_Y(t)]=p(t).
\]
When complete information transfer occurs, this
probability becomes unity.

Thus an exterior observer can distinguish the two
initial black hole states. If these states can be
prepared independently inside the classical event
horizon, such a process constitutes information transfer
from the interior to the exterior, which is forbidden
by the classical causal structure.

Our hypothesis therefore raises the possibility that
the causal structure of real spacetime is not the
complete causal structure governing quantum processes.

To appreciate this distinction, consider the complex
line element
\[
 ds_{\mathbb C}^2=
 g_{\mu\nu}(Z)dZ^\mu dZ^\nu,
 \qquad Z^\mu=X^\mu+iY^\mu.
\]
In ordinary real spacetime, the sign of the line element
allows us to distinguish timelike, spacelike and null
directions. A complex line element, however, does not
admit such a classification by its sign.

Even taking the real part of the complex line element
at a point on the real section gives
\[
 \operatorname{Re}(ds_{\mathbb C}^2)
 =
 g_{\mu\nu}(X)
 \left(dX^\mu dX^\nu-dY^\mu dY^\nu\right).
\]
To see the significance of the negative sign in the
second term, consider a local orthonormal frame in which
$g_{\mu\nu}=\operatorname{diag}(-1,1,1,1)$. We then have
\begin{align*}
 \operatorname{Re}(ds_{\mathbb C}^2)
 ={}&-(dX^0)^2+\sum_{j=1}^{3}(dX^j)^2\\
    &+(dY^0)^2-\sum_{j=1}^{3}(dY^j)^2.
\end{align*}
The negative sign preceding the imaginary-coordinate
contribution reverses its signature relative to that
of the real-coordinate contribution. Thus the combined
quadratic form has four positive and four negative
directions, giving it the signature $(4,4)$.

A quadratic form of signature $(4,4)$ supplies no unique
future light cone. We take the ordering parameter $\tau$ to
increase strictly along each allowed transfer. A sequence of
such transfers cannot form a closed causal cycle. The existence
of the cross-horizon interaction is a physical postulate of the
law given below, independent of this ordering condition.

\section{The proposed dynamical law of stochastic quantum exchange}
\label{sec:law}

\noindent\textbf{Physical postulate.}
\emph{During evaporation the degrees of freedom of the collapsing
system and the outgoing radiation undergo coherent exchange across
the classical horizon. Each information-bearing excitation couples
to a fresh outgoing mode through Eq.~\eqref{H}. The two stochastic
orientations reverse together. The coupling ends at the first
complete conversion of the excitation, after which the outgoing
mode remains accessible. Evaporation exhausts the occupied input
registers.}

\subsection{Correlated reversals}

In Eq.~\eqref{alignment}, $s=\eta/V$ is a displacement parameter
on a regular patch with $V\ne0$. To distinguish it from a direction
of motion, write $u_j=\eta_j/V_j$ for the corresponding displacement
of system $j=B,A$. For example, a continuous persistent motion
along this local direction can be written as
\[
 u_j(\tau)=u_j(0)+\nu_j\int_0^\tau \sigma_j(v)\,dv ,
 \qquad \nu_j>0 ,
\]
where $\nu_j$ has dimensions of inverse time. It is the sign of
the velocity that changes at a reversal. We couple to these signs
through $s_j=s_0\sigma_j$, with $s_0>0$, and prescribe
\begin{equation}\label{law_stochastic}
 \boxed{\sigma_B(\tau)=\sigma(\tau),\qquad
        \sigma_A(\tau)=\epsilon\sigma(\tau).}
\end{equation}
The sign $\epsilon=\pm1$ is fixed for the entire emission and
independent of the unknown input and the reversal history. The
common sign reverses at a Poisson rate $\lambda>0$~\cite{Kac},
\[
 \Pr[\sigma(\tau+d\tau)=-\sigma(\tau)\mid\sigma(\tau)]
       =\lambda\,d\tau+o(d\tau).
\]
The displacements remain continuous. Each reversal changes both
orientations and leaves $s_Bs_A=\epsilon s_0^2$ unchanged.
The exchange operator transfers the excitation, while the common
motion protects the accumulated phase from fluctuations in the
reversal times.

\subsection{Duration of an emission}

Let the pulse have $g(\tau)\geq0$ up to its end and sufficient
integrated strength to reach the first occupation zero. From
Eq.~\eqref{transfer} the end time $\tau_*$ satisfies
\begin{equation}\label{law_pulse}
 s_0^2\int_0^{\tau_*}g(\tau)\,d\tau=\frac{\pi}{2},
 \qquad
 \boxed{\tau_*=\frac{\pi}{2gs_0^2}\quad\text{for constant }g>0.}
\end{equation}
The law switches off the coupling at this time. Otherwise a
continuing exchange could return the excitation to $B$.
No measurement of the unknown state is involved in timing the
pulse. Its duration is independent of the reversal rate and the
history of the common sign.

For equally likely relative signs the mean interaction Hamiltonian
vanishes. Nevertheless, the two possible propagators at the end
of the pulse are $-iS$ and $+iS$. Both induce the same transformation
of the density operator. Averaging the Hamiltonian before evolving
would miss this exact transfer.

\subsection{Unitarity of the complete exchange}

One can keep a quantum record of the relative sign explicitly.
Let $Z$ have eigenvalues $\epsilon=\pm1$ on a two-state register
initially independent of the input. The Hamiltonian
$\hbar g(\tau)s_0^2 Z\otimes S$ is Hermitian. At completion its
propagator is
\[
 \exp[-i(\pi/2)Z\otimes S]=-iZ\otimes S .
\]
The sign register therefore evolves independently of the
transferred state at the end of the pulse. A record of the
common reversals can also be retained, since the propagator is
independent of their history. This gives a unitary representation
of the exchange including its stochastic control.

\subsection{From elementary emissions to complete evaporation}

Represent the initial information space by a fixed isometric
encoding in a tensor product of occupied registers $B_1,\ldots,B_m$.
The registers may be entangled with one another and with $Q$.
For each transfer let $W_j$ identify the internal basis of $B_j$
with that of the initially empty mode $A_j$. We assume that
subsequent propagation and detection preserve the outgoing modes
up to a known accessible isometry. Absorb it into the output
identification $W_{\rm out}$, together with the initial encoding
and $\bigotimes_j W_j$.

Applying Eq.~\eqref{swap} successively to a basis and using
linearity gives, up to one overall phase for each history,
\begin{equation}
 \ket{\Phi}_{BQ}\ket{\mathbf0}_A
 \longrightarrow
 \ket{\mathbf0}_B\,(W_{\rm out}\otimes\I_Q)\ket{\Phi}_{BQ}.
\end{equation}
The factor $\ket{\mathbf0}_B$ records the exhaustion of the
input excitations. It represents no surviving black hole.
The inaccessible controls carry no input dependence. In
particular, for any input $\rho$ the accessible channel is
\[
 \boxed{\mathcal N(\rho)=W_{\rm out}\rho W_{\rm out}^\dagger,
 \qquad W_{\rm out}^\dagger W_{\rm out}=\I_B.}
\]
This is the recovery criterion of Section~3 realised by the
proposed dynamics. The output must accommodate at least $\log_2 d$
qubits for an initial space of dimension $d$. The information is
carried by the transferred quantum amplitudes and their correlations
across the radiation. The exchange changes which degrees of freedom
carry the state, a different mechanism from small corrections to
independent Hawking pairs~\cite{Mathur}.

\section{Conclusion}

A black hole can emit radiation with a specified energy spectrum
without that spectrum telling us whether the radiation retains
the quantum state of the collapsing matter. We have answered the
latter question for a law of correlated stochastic exchange.

The criterion for completing an elementary emission is the
disappearance of the corresponding excitation from the black hole.
For the state-independent coupling studied here this condition is
both necessary and sufficient for recovery from the outgoing mode.
Synchronous reversals preserve the strength of the interaction
throughout each transfer. The result holds for arbitrary
superpositions and for states entangled with an external system.

The black hole information loss problem thus admits a resolution
within the proposed dynamical framework. The stochastic nature of
the underlying degrees of freedom is entirely compatible with the
unitary transfer of quantum information during black hole evaporation.

\clearpage
\appendix
\section{Kruskal coordinates}
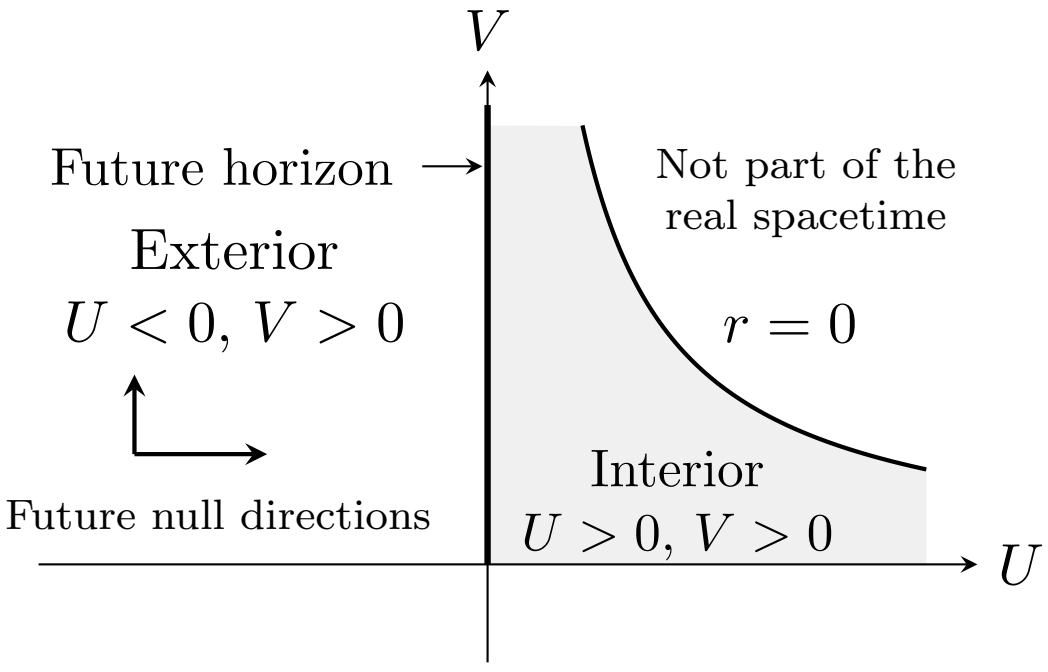
\begin{figure}[htbp]
\centering
\begin{tikzpicture}[scale=1.35,>=stealth]
 \fill[gray!12] (0,0)--(2.15,0)--(2.15,{1/2.15}) -- plot[domain=2.15:0.465,samples=100,variable=\x] ({\x},{1/\x}) -- (0,2.15)--cycle;
 \draw[->] (-2.2,0)--(2.4,0) node[right] {$U$};
 \draw[->] (0,-0.48)--(0,2.42) node[above] {$V$};
 \draw[very thick] (0,0)--(0,2.25);
 \draw[thick,domain=0.465:2.15,samples=100,smooth,variable=\x] plot ({\x},{1/\x});
 \node[anchor=west,fill=white,inner sep=1pt] at (1.12,1.18) {$r=0$};
 \node[align=center] at (-1.24,1.34) {Exterior\\$U<0$, $V>0$};
 \node[align=center,font=\small] at (0.93,0.29) {Interior\\$U>0$, $V>0$};
 \node[anchor=east,font=\small] at (-0.36,1.95) {Future horizon};
\draw[->] (-0.32,1.95)--(-0.025,1.95);
 \draw[->,thick] (-1.73,0.54)--(-1.08,0.54);
 \draw[->,thick] (-1.73,0.54)--(-1.73,0.93);
 \node[font=\scriptsize,anchor=north] at (-1.32,0.42) {Future null directions};
 \node[font=\scriptsize,align=center] at (1.56,1.82) {Not part of the\\real spacetime};
\end{tikzpicture}
\caption{Relevant part of the real Kruskal coordinate plane, drawn in null coordinates. Future-directed causal propagation has nondecreasing $U$ and $V$; the interior cannot send causal signals back across $U=0$. The curve $UV=1$ is the curvature singularity. The picture represents the stationary geometry, not a complete evaporating spacetime.}
\label{fig:kruskal}
\end{figure}

For the Schwarzschild geometry, the tortoise coordinate is
\[
 r_*=r+2M\ln\left|\frac{r}{2M}-1\right|.
\]
In the right exterior, introduce $u=t-r_*$ and $v=t+r_*$, and define
\[
 U=-e^{-u/(4M)},\qquad V=e^{v/(4M)}.
\]
Continuation through $U=0$ into the future interior ($U>0$, $V>0$) gives the regular metric used in the text. Figure~\ref{fig:kruskal} illustrates the relevant regions. In contrast to Schwarzschild coordinates, these coordinates allow us to discuss the same local analytic extension on both sides of the horizon.

\end{document}